# GPU Cybersecurity in Intelligent Transportation Systems and Beyond: An Overlooked Critical Concern

Sefatun-Noor Puspa[1] and Mashrur Chowdhury, Ph.D., P.E., F.ASCE[2]

[1] Ph.D. Student, Glenn Department of Civil Engineering, Clemson University, Clemson, SC 29634; email: spuspa@g.clemson.edu (corresponding author)

[2] Eugene Douglas Mays Chair of Transportation, Glenn Department of Civil Engineering, Clemson University, Clemson, SC 29634; email: mac@clemson.edu

## INTRODUCTION

Artificial intelligence (AI) is changing how intelligent transportation systems (ITS) collect and use information. ITS applications integrate advanced sensing, communication, and computing technologies to monitor, manage, and optimize transportation systems, thereby improving operational efficiency, enhancing traffic safety, reducing congestion and transportation-related emissions, and facilitating the safe, efficient, and reliable movement of people and goods. ITS applications, such as roadside video detection, traffic monitoring, and incident detection, rely on computers to process large amounts of sensor data. Graphics processing units (GPUs) help these applications perform computations within the time required for ITS operations (Gong et al. 2023). As the use of AI grows, so does the dependence of ITS infrastructure on these computing resources.

This dependence introduces a cybersecurity concern. Consider a roadside perception system that continues to receive video and detect vehicles but takes longer than expected to produce results because another program is consuming GPU resources. In this context, the application has not crashed, and communication has not stopped. Yet the information may arrive too late to support its intended use. A malicious workload could deliberately create such a condition.

Here, we discuss why GPU computational interference deserves attention in ITS. We examine the limitations of conventional monitoring, use observations from a roadside video traffic monitoring application to illustrate the concern, and offer lessons for ITS professionals and the broader civil engineering community.

## CYBERSECURITY MONITORING IN ITS

Cybersecurity monitoring for operational technology commonly involves network monitoring, intrusion detection, and system activity logging (Stouffer et al. 2023). However, GPU-based malicious activities can present additional challenges to conventional security detection mechanisms (Georgakas et al. 2025). As ITS increasingly relies on GPU-based computing for real-time operations, we argue that monitoring GPU runtime behavior should become an integral part of ITS cybersecurity practices.

Why does the GPU require separate attention? While the central processing unit (CPU) manages the application and launches computational tasks, the GPU executes these tasks using its own processing resources, memory, and scheduling mechanisms (Bakita and Anderson 2024). When multiple programs, whether legitimate or malicious, compete for GPU resources, they can delay application execution (Elvinger et al. 2025). Such interference may not be apparent through CPU monitoring alone. This is particularly concerning for real-time ITS applications, where timely computation is essential (Han et al. 2026). Therefore, GPU-specific monitoring should complement existing ITS cybersecurity practices.

## BENIGN GPU SHARING AND MALICIOUS WORKLOADS

Multiple applications can use the same GPU to make efficient use of computing resources. For example, an ITS application may run alongside roadside perception without affecting the performance required by either application. In contrast, a malicious workload may intentionally consume GPU processing resources or memory bandwidth to disrupt legitimate applications. Recent GPU security research has demonstrated how interference with GPU memory mechanisms can significantly slow down other applications running on the GPU (Nazaraliyev et al. 2025).

However, excessive computational demand from legitimate applications or software faults may produce similar effects. Therefore, high GPU utilization and reduced application performance alone are not sufficient to identify malicious activity. The challenge for transportation operators is to distinguish normal GPU workload sharing from computational interference that affects ITS services and may require cybersecurity investigation.

# VIDEO-BASED OBJECT DETECTION: AN EXAMPLE OF GPU WORKLOAD DEMAND

We examined a roadside video analysis application that processes two video streams concurrently to detect road users, such as vehicles and pedestrians. The application uses YOLOv8, a deep learning-based object detection model, and roadside video from the South Carolina Connected Vehicle Testbed at Clemson University (Chowdhury et al. 2018). The application ran on an NVIDIA GeForce RTX 4060 GPU under three conditions: baseline operation, benign workload sharing, and controlled GPU compute pressure. The last condition represents the computational demand that a malicious workload could create.

This application maintained similar performance during baseline operation and benign GPU sharing, with average processing times of 11.6 and 11.8 ms for the two video streams, respectively. However, under excessive GPU resource demand created by the malicious workload, the frame rate decreased by approximately 72%, from 79.5 to 22.5 frames/s (Fig. 1), while the average processing time increased to 41.3 ms. Furthermore, 91.3% of perception cycles exceeded the experimental timing requirement of 33 ms (Fig. 2), corresponding to a video processing rate of 30 frames/s (Yang et al. 2020). Despite this significant performance degradation, the application remained operational and recovered once the excessive workload stopped.

GPU runtime measurements help explain this behavior. During baseline operation and benign sharing, GPU utilization remained around 59%, indicating that the additional benign workload did not substantially increase computational demand. Under the malicious workload, utilization reached approximately 95.8%, leaving limited processing capacity for the perception application (Fig. 3). GPU temperature also increased from approximately 34°C to 73-74°C during sustained computational activity.

These observations highlight an important cybersecurity concern: malicious GPU workloads, such as unauthorized cryptocurrency mining or resource-exhaustion attacks, could disrupt ITS services without causing an application crash or system failure. Although the application continued running, its ability to deliver timely information was substantially compromised. Combining application performance measurements with GPU runtime measurements provides a better understanding of when and how computational interference affects ITS applications.

# LESSONS LEARNED

As ITS becomes increasingly dependent on GPU-based computing, cybersecurity practices need to account for disruptions that may not result in visible system failures. An application that remains operational does not necessarily provide its intended service. For example, a roadside object detection system may continue detecting vehicles and pedestrians while failing to deliver results within the required time. Transportation agencies should therefore consider timely computation as part of service availability. Measurements such as frame rate, inference latency, and missed deadlines should complement conventional system availability checks. Acceptable performance limits should be established according to the operational requirements of individual ITS applications.

As GPUs perform an increasing share of computation in ITS, cybersecurity monitoring should extend beyond network communication and CPU activity. GPU telemetry, including utilization, memory activity, power consumption, temperature, and clock behavior, can provide additional insight into ongoing computational activities (NVIDIA 2026). However, these measurements become more meaningful when interpreted alongside application performance. For example, high GPU utilization may be acceptable during normal operation, but sustained high utilization accompanied by missed detection deadlines should prompt further investigation. We suggest combining GPU runtime measurements with application performance metrics, an approach referred to as GPU observability, to better understand computational interference. This capability should be incorporated into existing ITS cybersecurity monitoring rather than used solely for performance optimization.

Understanding how much of the GPU is being used is important, but understanding which programs are using it is equally necessary from a cybersecurity perspective. Transportation agencies should maintain records of authorized GPU workloads and monitor process-level GPU activity where supported. Unexpected GPU usage, particularly when accompanied by reduced application performance, may indicate unauthorized computational activity.

A GPU-enabled transportation application that performs well under normal conditions may not maintain the same performance when competing workloads are present. Therefore, evaluating a system under normal operating conditions alone is insufficient to understand its resilience to computational interference. Transportation agencies and system developers should assess whether critical applications can meet their timing requirements under unexpected GPU demand. Allocating dedicated GPU resources to critical applications, workload prioritization, and recovery mechanisms should be considered during system design and procurement rather than only after a disruption occurs.

As AI-enabled applications become more integrated into ITS operations, GPUs should no longer be viewed simply as hardware accelerators. Their performance directly influences the availability of transportation information and services. We suggest that ITS cybersecurity risk assessments explicitly consider computing hardware, the applications that depend on it, and the consequences of computational disruption. This requires closer collaboration among transportation professionals, computing system developers, and cybersecurity professionals.

## IMPLICATIONS FOR OTHER CIVIL ENGINEERING APPLICATIONS

The cybersecurity concerns associated with GPU-based computing extend beyond transportation. GPUs are increasingly used in civil engineering applications, including flood simulations using LISFLOOD-FP 8.1 (Sharifian et al. 2023), urban microclimate modeling using CityFFD (Mortezazadeh et al. 2022), and large-scale seismic soil-structure interaction analysis (Zhao et al. 2024). As these applications become more dependent on GPU computation, unexpected or malicious workloads could interfere with their execution and delay the availability of engineering information.

However, the consequences of such interference depend on how the information is used. A delay in an offline structural simulation may primarily affect productivity, whereas a delay in flood forecasting during an emergency could affect the timeliness of critical decisions. Therefore, the importance of GPU cybersecurity should be evaluated not only in terms of computational performance but also in terms of the engineering decisions and infrastructure services that depend on it. We encourage the broader civil engineering community to consider GPU observability and computational reliability when developing, deploying, and securing GPU-dependent applications, especially those that are critical to public safety.

# CONCLUSION AND DISCUSSION

Our roadside perception experiment demonstrates how computational interference can significantly reduce the performance of an ITS application without causing it to stop functioning. We argue that GPU observability should be integrated into ITS cybersecurity monitoring by linking application performance, GPU runtime behavior, and workload authorization. Furthermore, GPU observability and the assessment of GPU-related security risks should be integrated into civil engineering applications that rely on GPUs and directly impact public safety.

# DATA AVAILABILITY STATEMENT

Some or all data, models, or code that support the findings of this study are available from the corresponding author upon reasonable request (GPU runtime measurements and application performance data).

# ACKNOWLEDGMENTS

This work is based upon work supported by the National Center for Transportation Cybersecurity and Resiliency (TraCR), a U.S. Department of Transportation National University Transportation Center headquartered at Clemson University, Clemson, South Carolina. The opinions and conclusions are those of the authors and do not necessarily reflect the views of TraCR or the U.S. Government.

# REFERENCES

Bakita, J., and J. H. Anderson. 2024. “Demystifying NVIDIA GPU Internals to Enable Reliable GPU Management.” Proc., IEEE Real-Time and Embedded Technology and Applications Symp., 294–305. https://doi.org/10.1109/RTAS61025.2024.00031.

Chowdhury, M., M. Rahman, A. Rayamajhi, S. Khan, M. Islam, Z. Khan, and J. Martin. 2018. “Lessons Learned from the Real-World Deployment of a Connected Vehicle Testbed.” Transp. Res. Rec. 2672 (22): 10–23. https://doi.org/10.1177/0361198118799034.

Elvinger, P., F. Strati, N. E. Jerger, and A. Klimovic. 2025. “Understanding GPU Resource Interference One Level Deeper.” Proc., ACM Symp. on Cloud Computing. https://doi.org/10.1145/3772052.3772270.

Georgakas, I., E. Papadogiannaki, K. Georgopoulos, and S. Ioannidis. 2025. “PCIe Monitoring for Secure Code Execution in Heterogeneous System Architectures.” Proc., IEEE International Conf. on Cyber Security and Resilience, 159–165. https://doi.org/10.1109/CSR64739.2025.11130157.

Gong, T., L. Zhu, F. R. Yu, and T. Tang. 2023. “Edge Intelligence in Intelligent Transportation Systems: A Survey.” IEEE Trans. Intell. Transp. Syst. 24 (9): 8919–8944. https://doi.org/10.1109/TITS.2023.3275741.

Han, M., R. Chen, W. Shen, H. Zhang, J. Yang, and H. Chen. 2026. “Real-Time, Work-Conserving GPU Scheduling for Concurrent DNN Inference.” ACM Trans. Comput. Syst. 44 (1): 1:1–1:42. https://doi.org/10.1145/3768622.

Mortezazadeh, M., L. L. Wang, M. Albettar, and S. Yang. 2022. “CityFFD—City Fast Fluid Dynamics for Urban Microclimate Simulations on Graphics Processing Units.” Urban Clim. 41: 101063. https://doi.org/10.1016/j.uclim.2021.101063.

Nazaraliyev, R., Y. Zhang, S. B. Dutta, A. Marquez, K. Barker, and N. Abu-Ghazaleh. 2025. “Not so Refreshing: Attacking GPUs Using RFM Rowhammer Mitigation.” Proc., 34th USENIX Security Symp., 5641–5660. https://www.usenix.org/conference/usenixsecurity25/presentation/nazaraliyev.

NVIDIA. 2026. “NVIDIA System Management Interface (nvidia-smi) Documentation.” https://docs.nvidia.com/deploy/nvidia-smi/.

Sharifian, M. K., G. Kesserwani, A. A. Chowdhury, J. Neal, and P. Bates. 2023. “LISFLOOD-FP 8.1: New GPU-Accelerated Solvers for Faster Fluvial/Pluvial Flood Simulations.” Geosci. Model Dev. 16: 2391–2413. https://doi.org/10.5194/gmd-16-2391-2023.

Stouffer, K., M. Pease, C. Tang, T. Zimmerman, V. Pillitteri, S. Lightman, A. Hahn, S. Saravia, A. Sherule, and M. Thompson. 2023. Guide to Operational Technology (OT) Security. NIST Special Publication 800-82, Rev. 3. Gaithersburg, MD: National Institute of Standards and Technology. https://doi.org/10.6028/NIST.SP.800-82r3.

Yang, S., E. Bailey, Z. Yang, J. Ostrometzky, G. Zussman, I. Seskar, and Z. Kostic. 2020. “COSMOS Smart Intersection: Edge Compute and Communications for Bird’s Eye Object Tracking.” Proc., IEEE

International Conf. on Pervasive Computing and Communications Workshops. https://doi.org/10.1109/PerComWorkshops48775.2020.9156225.

Zhao, M., Q. Ding, S. Cao, Z. Li, and X. Du. 2024. “Large-Scale Seismic Soil–Structure Interaction Analysis via Efficient Finite Element Modeling and Multi-GPU Parallel Explicit Algorithm.” Comput.-Aided Civ. Infrastruct. Eng. 39 (12): 1886–1908. https://doi.org/10.1111/mice.13163.

## FIGURE CAPTION LIST

Fig. 1. Perception frame rate under different GPU workload conditions.

Fig. 2. Effect of GPU workload conditions on perception latency.

Fig. 3. Runtime GPU utilization across experimental scenarios.

## FIGURES

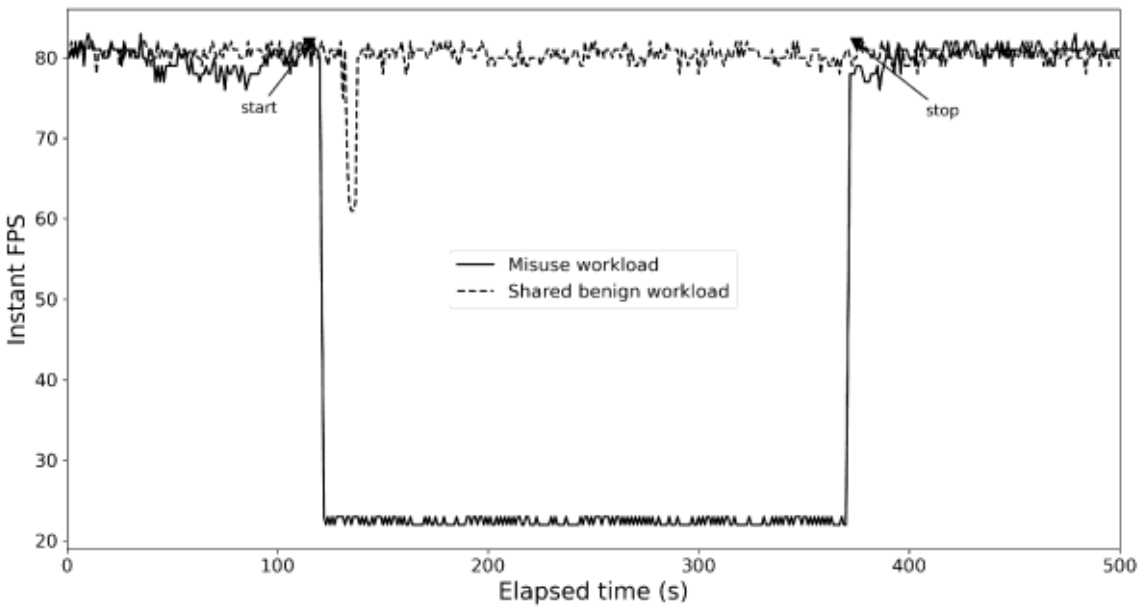

Fig. 1. Perception frame rate under different GPU workload conditions.

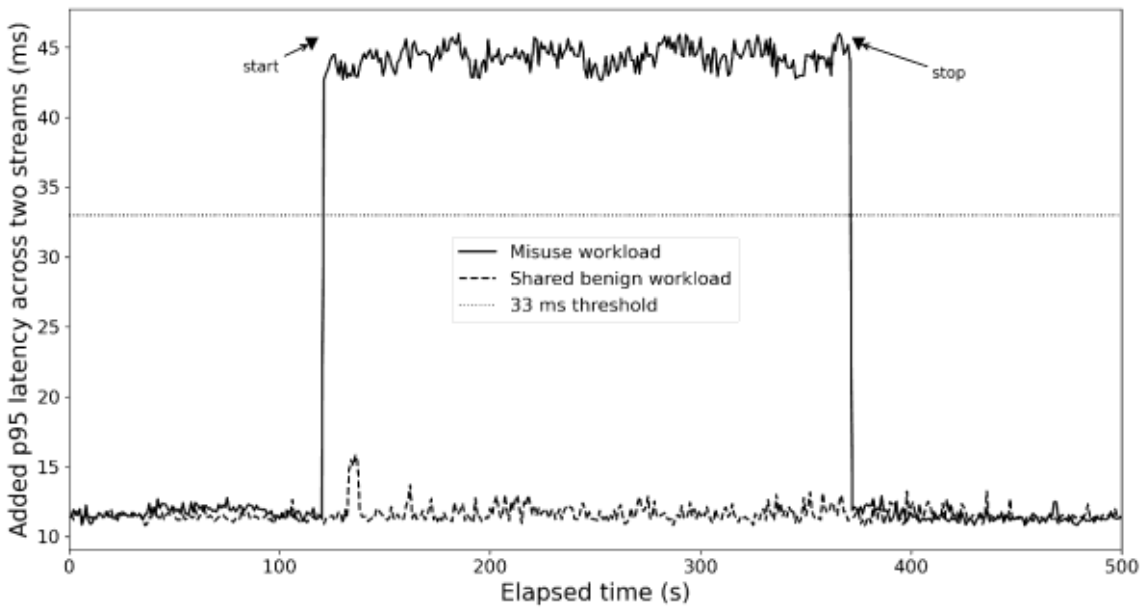

Fig. 2. Effect of GPU workload conditions on perception latency.

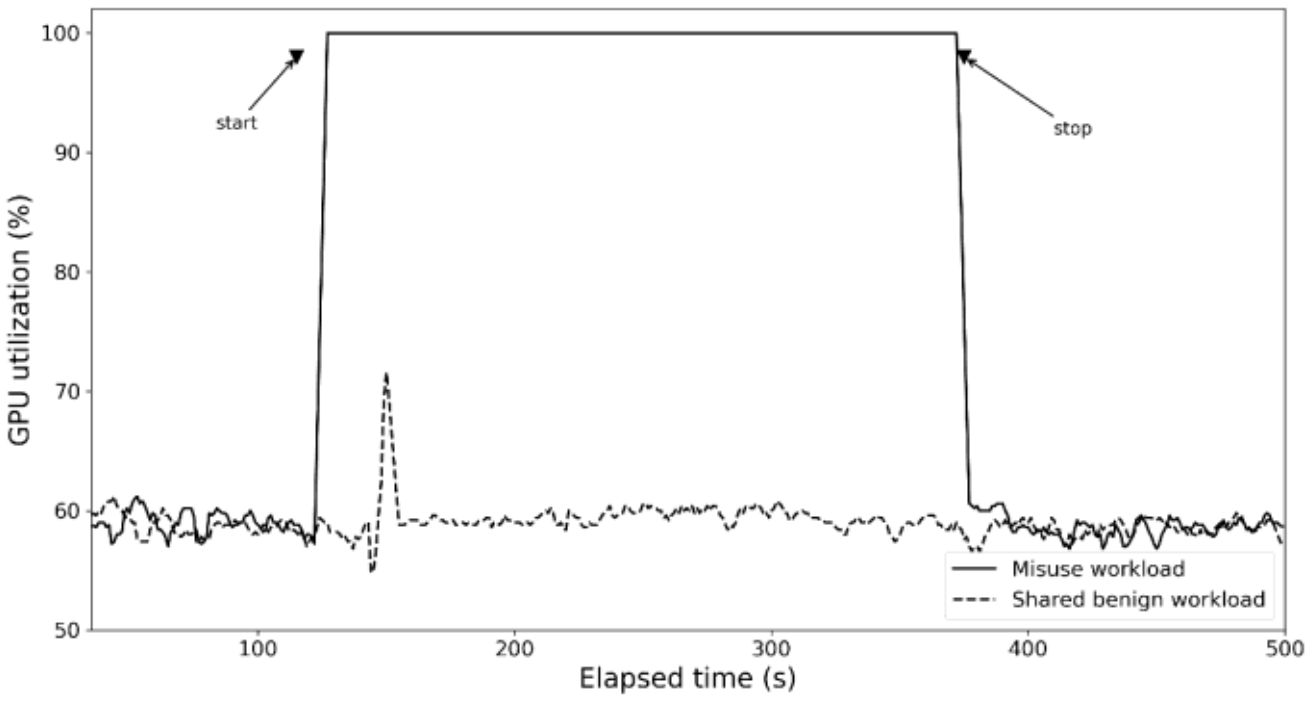

Fig. 3. Runtime GPU utilization across experimental scenarios.